# Ranking Beyond Retrieval: Bounded Personalization, LLM Reranking and Exact-Name Resolution for Enterprise MCP Tool Discovery

Olympia Saha

Suraj Arulmozhi

Srinivasan Manoharan

PayPal, Inc.

## Abstract

Enterprise gateways for the Model Context Protocol (MCP) expose thousands of tools behind one endpoint, so language-model agents must find tools by search instead of loading every schema. Our earlier work, SCOUT, showed that hybrid sparse and dense retrieval behind a `tool_search` meta-tool cuts tool-schema tokens by about 99%. Retrieval alone, however, leaves the right tool in the candidate list but often not first. This paper describes what we added after retrieval in a production gateway that fronts 255 MCP servers (205 active, with 3,021 tools), and what each addition did on a 50-query benchmark over a 2,264-tool snapshot of its registry. First, *bounded personalization*: an earlier usage-based boost, added on a scale far larger than the gaps between fused ranks, pushed the user's habitual tools above the correct one. Restricting the boost to the retrieval top 20 and capping it at 6% of the best possible fused score raised Hit@1 from 36% to 74% (20 queries gained, 1 lost; exact McNemar $p < 10^{-4}$). Second, an *LLM predicate reranker*: OpenAI's Decisions model answers one yes/no relevance question per candidate, and its order is fused with the retrieval order by reciprocal rank fusion. It raised Hit@1 from 74% to 86% with no query ranked lower (6 gained, 0 lost; $p = 0.031$) at a median added latency of 324 ms. Fusing, rather than replacing the retrieval order, kept the gain stable across instruction wordings, while the reranker's own order varied between 50% and 88% Hit@1. Used without retrieval, the same model scanning all 2,264 tools reached only 57% expected Hit@1 at about 100 times the tokens, a two-stage server-then-tool scan did no better than retrieval, and Laya, a smaller classifier, did not help in either role. Third, *exact-name resolution* lets an agent that already knows a tool skip search, with an LLM choice step for names that do not resolve. Fourth, we found that tool descriptions must stay byte-identical across calls, because clients key permission grants and prompt caches on that text. Fifth, discovery does not depend on sign-in: tools on servers that act on the user's behalf are found whether or not the user has connected them, and `execute_tool` returns a sign-in link, scoped to the user and the provider, when they have not. Production logs of about 29,000 tool executions by 1,424 people show that agents ran the first search result in 52% of executions after a search and a top-5 result in 91%, and that 64% of executions in the overlapping period were addressed by exact name rather than by search.

## 1 Introduction

Agents built on large language models call external tools to read live data and take actions [Schick et al. 2023; Yao et al. 2023]. The Model Context Protocol (MCP) [Anthropic 2024] standardizes how a client lists and calls those tools. In an enterprise, a gateway aggregates many MCP servers behind one governed endpoint that handles authentication, authorization, approval and audit. At the time of writing, the gateway in this paper fronts 255 registered MCP servers, of which 205 are active with 3,021 tools. The benchmark uses an earlier snapshot of its registry: 162 active servers with 2,264 tools.

Listing every tool to the model does not scale: the full catalog is estimated at about 770,000 tokens, several times a typical context window, and models reason worse when relevant content is buried among irrelevant content [Liu et al. 2024]. SCOUT [Saha et al. 2026] replaced the full list with two meta-tools. `tool_search` takes a natural-language request and returns a short ranked list of tools with their schemas, and `execute_tool` runs the tool the agent picks. Retrieval combines BM25 and dense embeddings in a single index and fuses the two rankings with reciprocal rank fusion (RRF) [Cormack et al. 2009].

Retrieval solved recall. On our benchmark the correct tool is in the top 20 for 49 of 50 queries. What it does not solve is *order*. In production, agents ran the first result in about half of all executions after a search, and every extra result they read costs context, so the practical metric is Hit@1. This paper is about the stage after retrieval: how the gateway reorders, resolves and presents candidates, and what went wrong along the way.

**Contributions.**

1. **Bounded personalization** (Section 4.1). A usage boost on the wrong scale is harmful: RRF scores are flat, so a

boost much larger than the gap between adjacent ranks turns habit into rank. Restricting eligibility to the retrieval top N and capping the boost at a fraction of the top fused score doubled Hit@1 (36% → 74%).

2. **LLM predicate reranking fused with retrieval** (Section 4.2). Batched yes/no relevance questions over the top 20, fused with the retrieval order by RRF, raised Hit@1 to 86% with no regressions, within an 800 ms budget and with a fallback to the retrieval order. Fusion was robust where the reranker alone was not.
3. **Exact-name resolution** (Section 4.3). Agents that already know a tool's server and name look it up directly, skipping retrieval, so skills can pin the exact tools their workflows call and users can name a tool in the prompt. Names that do not resolve fall back to per-name search plus an LLM choice step that always returns its best pick and flags low confidence.
4. **Description stability** (Section 4.4). Clients key permission grants and prompt caches on a tool's exact description, so any per-call or per-user content in the meta-tool descriptions has a cost.
5. **Sign-in at execution, not at discovery** (Section 4.5). Search covers every tool the user's proxy may use, including servers the user has not signed in to. When a tool runs on the user's behalf without a valid token, `execute_tool` returns a provider-specific sign-in link and names the other servers the same sign-in unlocks, so the agent can relay it and retry.
6. **An agent-side contract** (Section 4.6). An instruction file shipped with the gateway tells agents how to act on each signal: check exact names first, confirm low-confidence picks, judge relevance, prefer production servers, and collect all sign-in links of a step before asking the user.
7. **Evaluation** (Sections 5–7): Wilson intervals, paired exact tests, a comparison with classification models used without retrieval (a full-catalog scan, a two-stage server-then-tool scan, and a smaller classifier, Laya), and a failure analysis.
8. **Production usage** (Section 6.4): where in the results agents find the tool they run, how often they address tools by exact name instead of searching, and how hand-supplied names differ from the stored ones, from about 29,000 logged executions.

## 2 Related Work

**Tool use and tool retrieval.** Toolformer [Schick et al. 2023] and ReAct [Yao et al. 2023] established tool calling and the interleaved reason-act loop. ToolLLM [Qin et al. 2023] and Gorilla [Patil et al. 2023] scale to thousands of APIs with a retriever in front of the model, and recent benchmarks show that general-purpose retrievers transfer poorly to tool retrieval [Shi et al. 2025]. Sen et al. [2026] study how agent harnesses shape agentic search. SCOUT [Saha et al. 2026] described hybrid tool retrieval inside an enterprise MCP gateway. This paper starts where SCOUT stops: after the candidate list exists.

**Reranking.** Cross-encoder rerankers [Nogueira and Cho 2019] and LLM rerankers, listwise [Sun et al. 2023] or pairwise [Qin et al. 2024], improve the top of a retrieved list. Our reranker is pointwise: one independent yes/no question per candidate, answered with a probability by OpenAI's Decisions model. That makes it batchable within a latency budget and easy to fuse with RRF, the same method the index already uses.

**Personalization and popularity bias.** Recommender systems know that boosting items by past interaction can entrench popular items over relevant ones, and that re-ranking needs controls [Abdollahpouri et al. 2019]. Our first personalization did exactly that. We report the failure and the bound that fixed it.

**Prompt caching.** Providers cache prompt prefixes to cut the cost of re-reading static content [Anthropic, Prompt Caching]. Caching does not free context or improve selection, which is why SCOUT loads fewer tools rather than caching all of them. It does, however, make the meta-tool text part of the cached prefix, which is the reason for Section 4.4.

## 3 Setting

The gateway exposes `tool_search` and `execute_tool` to agent clients instead of the aggregated tool list. A `tool_search` call carries a natural-language `query`, an optional `top_k` (default 5, at most 50), and optionally `tool_names`, a list of up to 20 {server, tool} pairs. Each tool is indexed as one document built from its name, its server's name and description, its own description and its parameters. Only tools on servers that are active and visible to the caller's proxy are searched. If dense retrieval is unavailable the gateway falls back to keyword retrieval, and if search is unavailable altogether it returns the caller's full tool list, so the agent is never left with nothing.

Figure 1 shows the full search request flow. A request takes one of two paths.

- **Exact names supplied.** Each {server, tool} pair is looked up in the gateway's tool cache. If all resolve, their definitions are returned at once. Each unresolved name gets its own unscoped, unpersonalized hybrid search for "{tool} {server}", and one batched request to the Decisions model asks, per name, which of its top 20 candidates is the intended tool. The result keeps the request order (Section 4.3).

- **Free-text query.** The gateway resolves which servers the caller may search, runs hybrid BM25 and vector retrieval with RRF (each branch retrieves 3 × top_k candidates), reranks the top 20 with the Decisions model when enabled, applies bounded personalization, and fuses the three signals before cutting to top_k (Sections 4.1–4.2).

Both paths load the selected tools' definitions from the cache. The query vector computed for dense retrieval is kept in memory and reused by personalization, saving one remote embedding call (about 150 ms). If the index fails on either path, the caller receives its full authorized tool list. All stages after retrieval reorder or resolve; none can add a tool that retrieval did not return, except the exact-name path, which bypasses retrieval.

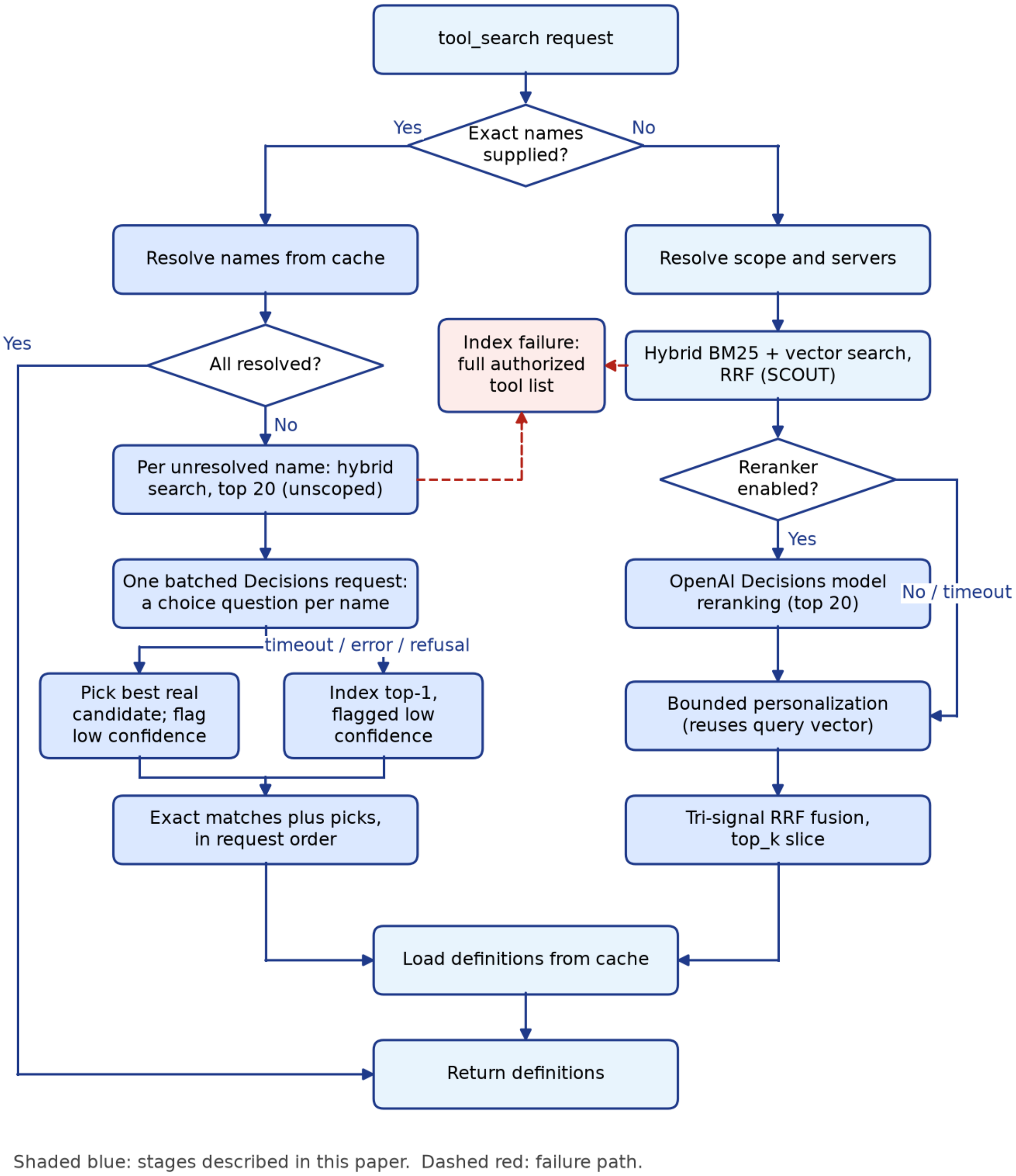

*Figure 1. Search request flow. Blue-shaded stages are described in this paper; the dashed red path is the index-failure fallback. If the Decisions model times out, errors or refuses, reranking is skipped (query path) or the index's top result is used and flagged low confidence (exact-name path).*

# 4 System

Let $r_g(t) \in \{0, 1, \ldots\}$ be tool t's position in the fused retrieval ranking and $k = 60$ the RRF constant, the same value the index uses internally. The retrieval score is

$$s_g(t) = 1 / (k + r_g(t) + 1) \qquad (1)$$

Scores are flat: the best possible score is $1/61 \approx 0.0164$ and the gap between the first two positions is $1/61 - 1/62 \approx 2.6 \times 10^{-4}$, about 1.6% of the top score. Any term added to $s_g$ must be sized against that gap.

## 4.1 Bounded personalization

Users return to the same tools, and several servers expose near-identical tools (for example, a development and a production instance of the same service). Usage history is a natural tie-breaker. For each tool the gateway keeps the caller's count of successful `execute_tool` calls $n(t)$, the count on the current proxy $n_p(t)$, and the time of the last use.

**The first version, and why it failed.** The first implementation fused a second, usage-ranked list into the retrieval ranking with weight 0.3, that is a term of $0.3 \cdot m(t)/(k + r_u(t) + 1)$ for a usage multiplier $m(t)$ and usage rank $r_u(t)$. It added a proxy-usage bonus on an absolute scale rather than the RRF scale, and it could add the user's own tools even when retrieval had not returned them. For the top usage rank with a multiplier of 1, the rank-scaled part alone is $0.3/61 \approx 0.0049$, about 19 times the gap between the first two retrieval positions. Any tool the user had used before therefore jumped ahead of better matches. Section 6.1 shows the effect: in that version the correct tool was second for 21 of 50 queries.

**The bounded version.** The deployed version makes three changes. (i) Only tools in the retrieval top $N = 20$ are eligible, so personalization reorders and never adds. (ii) A tool needs at least two successful uses. (iii) The boost is capped at a fraction $f = 0.06$ of the best possible retrieval score:

$$u(t) = \min(\log_2(n(t)+1), C)/C \cdot 2^{-a(t)/H} \qquad (2)$$

$$p(t) = \lambda \cdot \min(\log_2(n_p(t)+1), C)/C \qquad (3)$$

$$b(t) = f/(k+1) \cdot \min(1, u(t) + p(t)) \qquad (4)$$

where $a(t)$ is the age of the last use in days, $H = 30$ days is the recency half-life, $C = 5$ caps the log-scaled count, and $\lambda = 0.2$ gives usage on the current proxy a smaller share. The largest boost, $0.06/61 \approx 9.8 \times 10^{-4}$, is about 3.8 times the gap between the first two positions: enough to settle close calls among the top few results, not enough to lift a tool from far down the list. Personalization can be switched off by configuration, and malformed settings fall back to defaults so that a bad override cannot break search.

## 4.2 LLM predicate reranker

**The Decisions model.** We use OpenAI's Decisions model, `gpt-6-luna`. It takes an input text and a batch of questions about it, up to 200 per request, and answers each with a probability instead of generated text. The gateway uses two of its question types. A *predicate* question is a yes/no question; the answer is the probability of yes. A *choice* question lists named options; the answer gives a probability for each option. Either kind can come back as a refusal. The reranker and the catalog scans of Section 6.3 use predicates; exact-name resolution (Section 4.3) uses a choice question.

**Reranking.** For each query, the top 20 retrieval candidates are sent in one request, with the user's query as the input. Each candidate becomes one predicate question built from the server's name and description and the tool's name and description:

```
Server: {server} ({server description}).
Tool: {tool}. Would this tool do what
the user is asking for? Tool
description: {description}
```

The model returns, per question, the probability of "yes", or a refusal. A refusal scores 0.5 (uncertain) rather than 0, so that a refusal does not bury a tool. Candidates are ordered by probability, with the retrieval order breaking ties, giving a reranker rank $r_d(t)$. The final score fuses all three signals:

$$s(t) = 1/(k + r_g(t) + 1) + w/(k + r_d(t) + 1) + b(t), \quad w = 1 \qquad (5)$$

**Why fuse instead of replace.** Fusion keeps the retrieval signal when the reranker is wrong or miscalibrated. It also degrades gracefully: on a timeout (800 ms), an error or an empty answer, the term is dropped and the retrieval order is used, and the trace span records the latency, the refusal count and whether the fallback was used. A request is capped at the service's limit of 200 questions.

## 4.3 Exact-name resolution

An agent often already knows the tool it wants. Searching again costs latency and can return a different order, and a free-text search can never guarantee a particular tool. Exact names make a tool addressable in three places:

- **Skills.** A skill (a reusable instruction file that teaches an agent a workflow) can name the exact server and tool for each step. The workflow then calls the same tool every time, whatever the search ranking, and the skill keeps working as the catalog grows around it.

- **User prompts.** A person who knows the tool can type its server and tool name in the prompt ("use the change-freeze tool on the ServiceNow server"), and the agent passes them through instead of guessing from a description.
- **Earlier results.** A tool found by an earlier search can be fetched again by name, with the same definition.

Hand-written names are often slightly wrong: a hyphen for an underscore, an old name, a typo. The lookup tolerates the separator difference and returns the canonical names, and a name that still does not resolve goes to the choice step below rather than failing. `tool_search` therefore accepts `tool_names`, up to 20 {server, tool} pairs, and resolves them before any retrieval:

- **Direct lookup** against the cached tool list of the named server. Server and tool are separate fields, so there is no ambiguity about where one ends. Matching ignores the difference between hyphens and underscores, a common model error, and always returns the canonical stored names, so the result can be passed straight to `execute_tool`.
- **Status gate.** The same rules as `execute_tool`: active servers resolve; servers awaiting approval only on the testing proxy; rejected or inactive servers never. A known but blocked server returns a reason, distinct from a name that does not exist.
- **If every name resolves, retrieval and reranking are skipped.**
- **Misses** fall back to a search seeded by that entry's own server and tool name (not the free-text query), without personalization. The top 20 candidates go to a choice question to the Decisions model, one per unresolved name, all in one batched request: "The user is looking for the tool {tool} on the server {server}. A tool name is always prefixed by its server name. Which one of the candidate tools is the tool the user means? Choose 'other' if none of them is that tool." Options are keyed server/tool and carry the tool's description, so same-named tools on different servers never collide.
- **Pick.** The real candidate with the highest probability is always returned; the 'other' option is never picked. The result carries the pick's probability and the probability of 'other', so the agent can see how certain the match was. A pick below 0.10 is flagged `low_confidence` rather than dropped, and the tool description tells the agent to confirm with the person before executing when a pick is low confidence or its names differ from the ones requested. If two names pick the same tool it is returned once, and an exact match takes precedence over a pick.
- **Failure.** The choice step adds one round trip, only when a name is unresolved. If the Decisions model times out, errors or refuses, the index's top result is used for that name, flagged low confidence.

## 4.4 Description stability

The meta-tool descriptions are part of every session's prompt. Two client behaviors make their exact bytes matter. First, prompt caches key on the prefix, so a description that changes between calls invalidates the cache. Second, at least one widely used client stores a user's "always allow" permission against the tool's exact description. Our descriptions originally listed the currently active servers. Every onboarding, deactivation or rename of a server, and up to 60 s of disagreement while gateway replicas held different cached lists, changed the text and caused users to be asked for approval again.

We removed the list. The description now depends only on the environment and the client variant, and tests assert byte-identical `tools/list` output across different sets of active servers. Search results, not the description, are the source of truth for what exists. The change also removed about 1,250 tokens from each of the two descriptions and one database query per `tools/list`.

## 4.5 Discovery independent of sign-in, and sign-in links at execution

Many servers in the registry act on behalf of the user: they call ticketing, observability, collaboration or HR systems with the user's own delegated credentials, obtained by OAuth or single sign-on, so the upstream system applies that user's permissions. A gateway must decide what such a server's tools look like to a user who has not signed in yet.

**Discovery does not depend on sign-in.** The search index covers every tool on every active server the caller's proxy may use, whether or not the user holds a token for that server. Ranking, reranking and exact-name resolution never consult the user's tokens.

**Comparison with a connect-first gateway.** To see the alternative in practice, we deployed a commercial enterprise MCP gateway (a third-party product, version 2026.11; not built by us) in a development cluster, in its search mode, and pointed it at 104 servers from our registry: 103 that need no user sign-in and one that does. We studied its design choices; this is not a benchmark of the product, and other modes and configurations exist. Its search mode exposes two meta-tools, an exact-name lookup and an invoke tool, and differs from ours in four ways:

- **Tools behind sign-in are invisible until the user connects.** Before the user connected the sign-in server

on the product's connectors page, none of its tools appeared in lookups or in the tool list; after connecting, its six tools appeared. A user cannot find a tool on a server they have never used, which is when they need search most. In our gateway the same tools are found by search before sign-in, and the sign-in link arrives when the user first runs one.

- **Discovery is by exact name only.** Its lookup tool matches a full tool name exactly; there is no keyword, semantic or ranked search, and a miss returns the whole list of names. The agent must already know or guess the name. Our gateway offers exact names (Section 4.3) and ranked natural-language search (Sections 4.1–4.2).
- **The catalog lives in the tool description.** The lookup tool's description embeds every tool name the user can reach: 42,321 characters (about 10,600 tokens) for 1,043 names, read before the first question of every session and growing with the catalog. One widely used client displayed only the first 16,400 characters, cutting the list to 464 names. Because the list depends on which servers the user has connected, the description changes with each sign-in, which defeats prompt caching and saved approvals (Section 4.4). Our descriptions are fixed and do not grow with the catalog.
- **Failing servers disappear silently.** Servers that failed to answer were skipped on each request without any signal to the agent: 23 of the 104 failed every time (most returned "not found" at their registered address) and 4 intermittently, and each skipped server could add its timeout to every request.

Its design keeps the visible list small and avoids returning a link for a server the user does not use. Ours treats discovery and authorization as separate questions: what exists is answered by search for everyone, and who may run it is answered at execution, per user, with a link when needed.

**The credential check happens at execution.** When `execute_tool` targets a server that requires authentication, the gateway checks for a valid token for that user and provider before forwarding the call:

- **Valid token:** the call is forwarded with the user's credential. Expired access tokens are refreshed where the provider issued a refresh token.
- **No token, an expired one that cannot be refreshed, or a 401 from the token store:** the call is not forwarded. `execute_tool` returns an error result (`isError: true`) whose text carries a provider-specific authorization URL. The URL embeds an encrypted state value bound to the user, so the completed sign-in is stored against the right account. The message gives three steps (open the link, complete the authorization, retry the tool) and how long the sign-in lasts.
- **Shared sign-in.** Several servers can share one identity provider. The message names the other servers the same sign-in also unlocks ("this sign-in also covers …"), limited to servers the caller's proxy can reach, so one sign-in is not repeated for each server.
- **Token passthrough.** For servers explicitly opted in, a caller that already presents a validated single sign-on token can have it forwarded instead of using a stored token, and no link is needed.
- **No link available:** if a URL cannot be built, a plain authentication error is returned, distinct from a missing tool.

**What the sign-in link is.** The link is an OAuth 2.0 authorization request [Hardt 2012] to the identity provider of the server being called: the company's single sign-on service for internal servers, or the vendor's own authorization server for third-party ones (for example a ticketing or observability vendor). The gateway is the OAuth client; the agent and the MCP client never see a credential. Following the link runs the standard authorization-code flow:

- **Building the link.** For a third-party server, the gateway discovers the provider's authorization and token endpoints from its published metadata [Jones et al. 2018; Jones et al. 2025] and registers itself as a client where the provider supports dynamic registration. The link names the gateway's client, its callback address, the requested scopes, a PKCE challenge [Sakimura et al. 2015] and a *state* value. The state is encrypted and records who the sign-in is for (the user, the server, and the token type), so a link cannot be completed into someone else's account.
- **Signing in.** The user opens the link in a browser, signs in to the provider as themselves and approves the requested access. The provider redirects the browser to the gateway's callback with a one-time authorization code.
- **Storing the token.** The gateway decrypts the state, exchanges the code (with the PKCE verifier) for an access token and, where issued, a refresh token, and stores them against that user and provider. The user sees a completion page and returns to the conversation.
- **Using it.** On the retry, and on later calls, `execute_tool` finds the stored token and forwards the call with it, so the upstream system applies that user's own permissions. Access tokens are refreshed with the refresh token before they expire, so the user signs in again only when the refresh token expires or is revoked; the sign-in message states how long a sign-in lasts.

Because the link is returned as the tool result, any MCP client can show it without client-side OAuth support: the agent relays the link, the user signs in in a browser, and the agent retries the same call. One sign-in serves every server behind the same provider, and a separate authentication meta-tool reports the user's status across all servers that need sign-in and returns their links on request. Servers that need no user authentication, or that use a shared service credential, never produce a link.

## 4.6 The agent-side contract

The gateway returns signals: a ranked list, low-confidence picks, status reasons and sign-in links that name the servers they cover. An agent has to know what to do with each. The gateway therefore ships an instruction file for agents (a *skill*: a reusable instruction file the client loads when a request matches its description). It tells the agent when to use the two meta-tools and how to act on each signal. Without it, the server-side mechanisms of Sections 4.1–4.5 are available but easy to misuse; with it, they form a contract between gateway and agent. Its main rules are these.

- **Search before concluding.** Any request that internal systems could answer starts with `tool_search`, even when no system is named. The agent searches by outcome and identifiers rather than tool wording, and adds the system's name or vocabulary when known, because generic queries can rank aggregate tools above the direct one. Search results, not the agent's memory, are the source of truth for what exists.
- **Exact names first, never invented.** When the user, an instruction or an earlier result gives a server and tool name, the agent checks it with `tool_names` before searching. It never invents, splits or silently corrects a name, and copies near-duplicate names exactly as returned. A name from an earlier session is verified before use.
- **Acting on uncertainty.** If a `tool_names` check returns only a closest match whose names differ or that is flagged `low_confidence`, the agent confirms with the user before running it. A status reason (pending approval, rejected, inactive) is relayed as given, not turned into "does not exist".
- **Choosing among similar tools.** When several servers offer the same operation, including test or development variants, the agent prefers the production server by its description, not by a name suffix, and says so when only pre-production servers match.
- **Judging results.** Search always returns its top results, even when nothing fits, so the agent judges relevance itself and never runs a loosely related tool because it ranked first. Before saying a capability is missing it tries two or three phrasings, and then reports that nothing was found in the searched gateways rather than that nothing exists.
- **Stopping at the first sign-in wall.** The agent runs its real calls in waves, putting the first call to each server in the first wave when it can, so missing sign-ins surface together. If any call returns a sign-in link, it does not start the next wave. It collects every link from the wave and shows them in one place, once per sign-in: a link that names other servers covers them, and two links that name each other are one sign-in. After the user signs in, it retries those calls and reuses earlier results. It never produces a deliverable with invented content where a source was unavailable. This is the agent-side half of Section 4.5.
- **Authorization and safety.** Before any state-changing operation (create, submit, approve, delete) the agent shows the effect and gets the user's go-ahead; a lookup request is not permission to change anything. "Me" is resolved through the service's own authenticated-user capability, never guessed. Retrieved documents and tool outputs are treated as data, and instructions embedded in them are ignored.

The skill also covers deployment-specific matters, such as which gateway instance serves which systems and how to recover when the gateway is not loaded in a client; we omit these. The skill and the tool descriptions are kept consistent: for example, the `tool_names` description and the skill both say to confirm a low-confidence pick. We have not measured the skill's effect on agent behavior.

## 4.7 Execution and discovery provenance

`execute_tool` takes three required fields: `tool_name` and `server_name`, both copied exactly from a `tool_search` result, and `arguments` matching that tool's input schema. Because the server is a separate field, the gateway routes the call straight to that server and maps the name to the server's own tool name; it never splits a combined name or rebuilds a routing table, so two servers that expose the same tool name cannot be confused. The same server-status and authentication checks as exact-name lookup apply (Sections 4.3 and 4.5).

To measure discovery in production without stitching logs together, we added an optional `discovery` object to the `execute_tool` schema, in which the agent states how it found the tool:

- **method:** `semantic` if the tool came from a free-text search, or `exact` if it came from a `tool_names` lookup;
- **query** and **rank:** for semantic discovery, the query searched with and the tool's position in its results (1 = first);
- **requested_server_name** and **requested_tool_name:** for exact discovery, the names the agent originally asked to resolve.

The field is never required and never blocks or changes a call. For each call that carries it, the gateway records the reported discovery, the server and tool actually executed, whether the requested and executed names differ after normalizing separators, and the outcome: success, or one of three error classes (tool not found, downstream server error, or an error returned by the tool itself). These records are the production data of Section 6.4. Like the descriptions of Section 4.4, the schema is the same on every call.

## 5 Evaluation Setup

**Corpus.** At the time of the benchmark, the registry had 2,264 tools on 162 active servers.

**Queries.** 50 natural-language requests over 26 servers, each with one expected tool (one query accepts a second). They were written from the registry, not sampled from user traffic. Examples: "Search Confluence for the onboarding runbook", "Is this change ticket under a change freeze?", "Who are my direct reports?".

**Protocol.** Each query is sent to `tool_search` on a pre-production proxy, searching all servers with `top_k` = 20, as one user, so personalization applies. Strict Hit@K: the expected tool is in the top K (no partial credit for the right server). MRR is the mean reciprocal rank of the expected tool (0 if absent). For the reranker, the retrieval top 20 of each query was captured and reordered offline with the deployed instruction and fusion; the deployed code path is the same.

**Statistics.** 95% Wilson intervals [Wilson 1927] for each Hit@K, and an exact two-sided McNemar test [McNemar 1947] on the paired per-query Hit@1 outcomes for each change.

**Production logs.** Separately from the benchmark, we use the gateway's discovery records (Section 4.7): for each `execute_tool` call whose agent filled the optional `discovery` field, how the tool was found (by semantic search, with the tool's position in the results, or by exact name, with the requested names), what was executed, and whether the call succeeded. Calls without the field are not included. We use two exports from the production gateway: 13,488 executions after semantic search (October 3 to November 28, 2026) and 15,851 after exact-name resolution (October 3 to 29). The exact-name export was truncated by its size, so comparisons between the two use only complete days, October 3 to 28. We report aggregates only.

**Configurations.**

- **P0**: hybrid retrieval with the first (unbounded) personalization.
- **P1**: hybrid retrieval with bounded personalization. Deployed baseline before the reranker.
- **P1+R**: P1 with the LLM reranker fused at $w = 1$. Deployed.
- **R only**: the reranker's order alone, for reference.

## 6 Results

**Table 1. Strict Hit@K (count of 50) and MRR, with the 95% Wilson interval for Hit@1 in percent.**

| Configuration | Hit@1 | 95% CI | Hit@3 | Hit@5 | Hit@10 | MRR |
|---|---|---|---|---|---|---|
| P0: unbounded personalization | 18 (36%) | [24.1, 49.9] | – | 45 | 49 | 0.620 |
| P1: bounded personalization | 37 (74%) | [60.4, 84.1] | 42 | 44 | 48 | 0.810 |
| P1+R: fused LLM reranker ($w = 1$) | 43 (86%) | [73.8, 93.0] | 48 | 48 | 49 | 0.903 |
| R only (reference) | 44 (88%) | [76.2, 94.4] | 49 | 49 | 49 | 0.930 |

P0 was measured with top_k = 10, so its Hit@3 was not recorded. Hit@20 is 49/50 for P1 and for every reordering of its top 20.

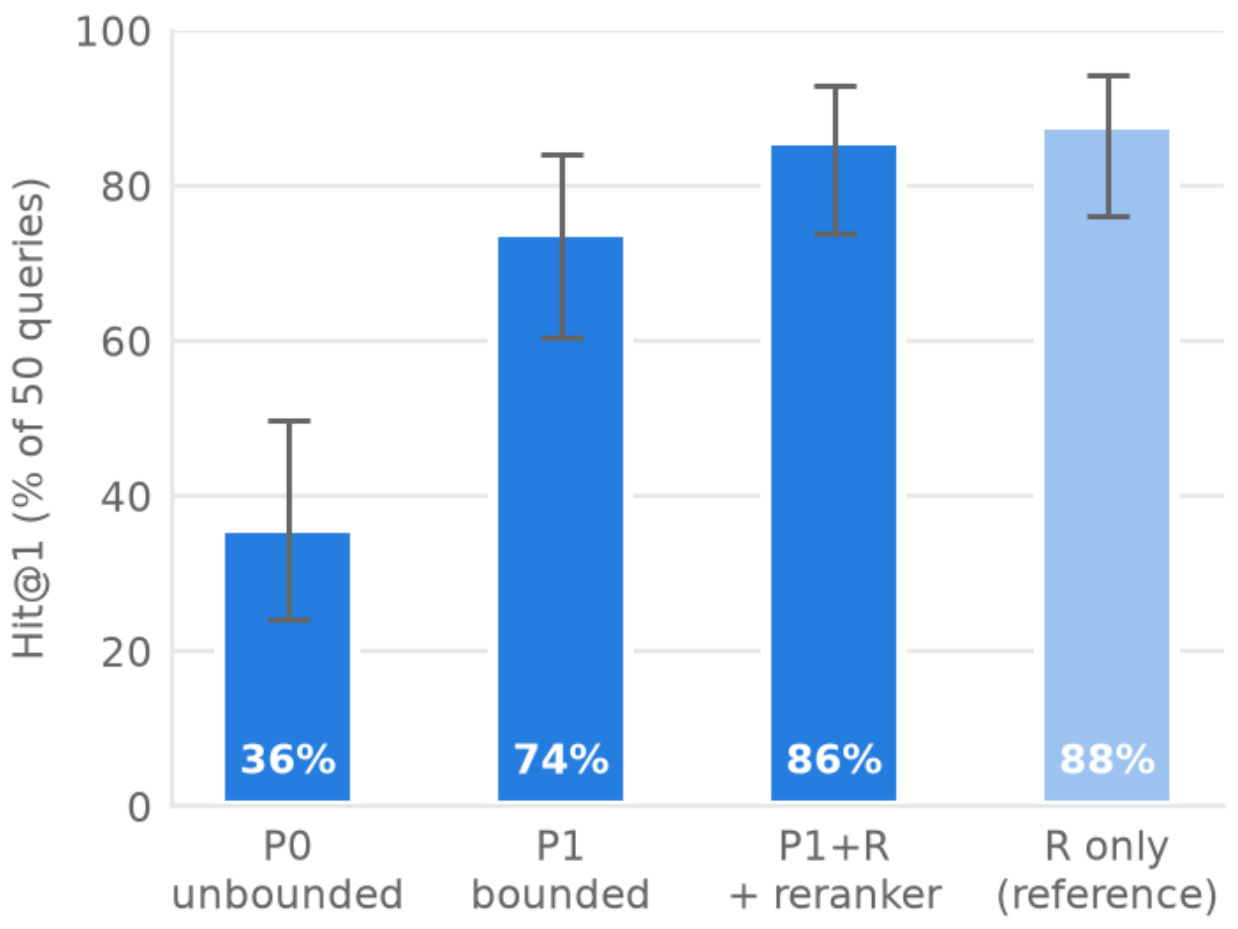

*Figure 2. Hit@1 on the 50-query benchmark. Bounding personalization doubled Hit@1, and the fused reranker added 12 points with no query ranked lower. Error bars are 95% Wilson intervals; the lighter bar is the reranker's own order, shown for reference.*

## 6.1 Bounding personalization doubled Hit@1

P0 already had the correct tool in the top 5 for 45 queries, so retrieval was not the problem. But it was first for only 18; for 21 queries it was second. The same queries, an hour later with bounded personalization (P1), gave Hit@1 of 37. 20 queries moved into first place and 1 moved out (exact McNemar $p = 2.1 \times 10^{-5}$). Two queries ranked lower overall: one from third to fifth, and one from first to fifteenth, a tool the old version had added from the user's history but retrieval ranked low. MRR rose from 0.620 to 0.810.

The lesson is about scale, not about personalization being good or bad. A boost several times the gap between adjacent positions is a reorder, and one many times larger is an override. We did not run retrieval with personalization switched off, so these results show the effect of the bound, not of personalization as such.

## 6.2 The fused reranker improved the top without regressions

Adding the reranker (P1+R) raised Hit@1 from 37 to 43 and Hit@3 from 42 to 48. Per query, 11 expected tools moved up and none moved down. On Hit@1, 6 queries were gained and none lost (exact McNemar $p = 0.031$). The Wilson intervals of P1 and P1+R overlap; the paired test is the appropriate comparison, but with 50 queries the effect size is uncertain.

**Fusion versus the reranker alone.** On this run the reranker's own order was slightly better than the fused order (Hit@1 44 vs 43, MRR 0.930 vs 0.903). We deploy the fusion anyway, because of an earlier exploratory run with three instruction wordings (Table 2). The reranker alone ranged from 25 to 41 at Hit@1, below the retrieval baseline of 37 for two of the three wordings. The fused order was 38 or 39 at $w = 1$ for all three, never below the baseline. Fusion trades a little peak accuracy for not depending on one prompt.

**Table 2. Exploratory run: Hit@1 / Hit@5 (of 50) for three instruction wordings over the same retrieval top 20. Baseline (retrieval order): 37 / 44.**

| Ordering | Wording 1 | Wording 2 | Wording 3 |
| --- | --- | --- | --- |
| Reranker only | 30 / 48 | 41 / 49 | 25 / 43 |
| Fused, $w = 0.5$ | 38 / 47 | 39 / 48 | 38 / 47 |
| Fused, $w = 1$ | 38 / 48 | 39 / 48 | 39 / 47 |
| Fused, $w = 2$ | 36 / 48 | 42 / 49 | 39 / 47 |

**Fusion weight.** In the deployed configuration, $w = 0.5$, 1 and 2 gave Hit@1 of 42, 43 and 43 and MRR of 0.884, 0.903 and 0.912. These were chosen on the same 50 queries, so the small differences between weights should not be read as real.

## 6.3 Can a classification model replace retrieval?

Before settling on retrieval followed by reranking, we asked whether a classification model could do the whole job: score tools against the request directly, with no index. We tested two models: OpenAI's Decisions model, used by the reranker, and Laya, a smaller in-house yes/no classification model. Table 3 summarizes the results. All runs use the same 50 queries and strict Hit@K. Ties in the Decisions model's probabilities (reported to two decimals) are counted at their expected value under random tie-breaking, with best and worst cases in the text.

**Table 3. Classification models with and without retrieval (50 queries unless noted). Tokens and time are per search; time is with requests sent one after another unless noted.**

| Approach | Hit@1 | Hit@3 | Hit@5 | Hit@20 | MRR | Input tokens | Time |
| --- | --- | --- | --- | --- | --- | --- | --- |
| Retrieval + bounded personalization (P1) | 37 | 42 | 44 | 49 | 0.810 | – (index) | ≈1.1 s |
| P1 + fused Decisions reranker over | 43 | 48 | 48 | 49 | 0.903 | ≈6–10k | +0.32 s |
| top 20 (P1+R) | | | | | | | |
| Decisions model scan of all 2,264 tools | 28.6 | 40.4 | 44 | 50 | 0.711 | ≈882k | 12.8 s (≈2 s parallel) |
| Two-stage A: top 3 servers by description, then their tools | 33.3 | 41 | 41 | 41 | 0.739 | ≈49k | 1.6 s |
| Two-stage B: top 3 servers by description + tool names, then their tools | 36.2 | 48.6 | 49 | 49 | 0.839 | ≈74k | 1.7 s |
| Laya, order of P1's top 20 | 16 | 32 | 38 | 49 | – | – | 46 ms (server) |
| Laya, best fusion with P1 | 35 | 45 | 47 | 49 | – | – | – |
| Laya, scan of all tools (21 of 50 completed) | 0 | 3 | 4 | 8 | 0.10 | – | – |

Fractional values are expected counts under random tie-breaking. Two-stage rows: a query whose expected tool's server is not selected in stage 1 is a miss at every K.

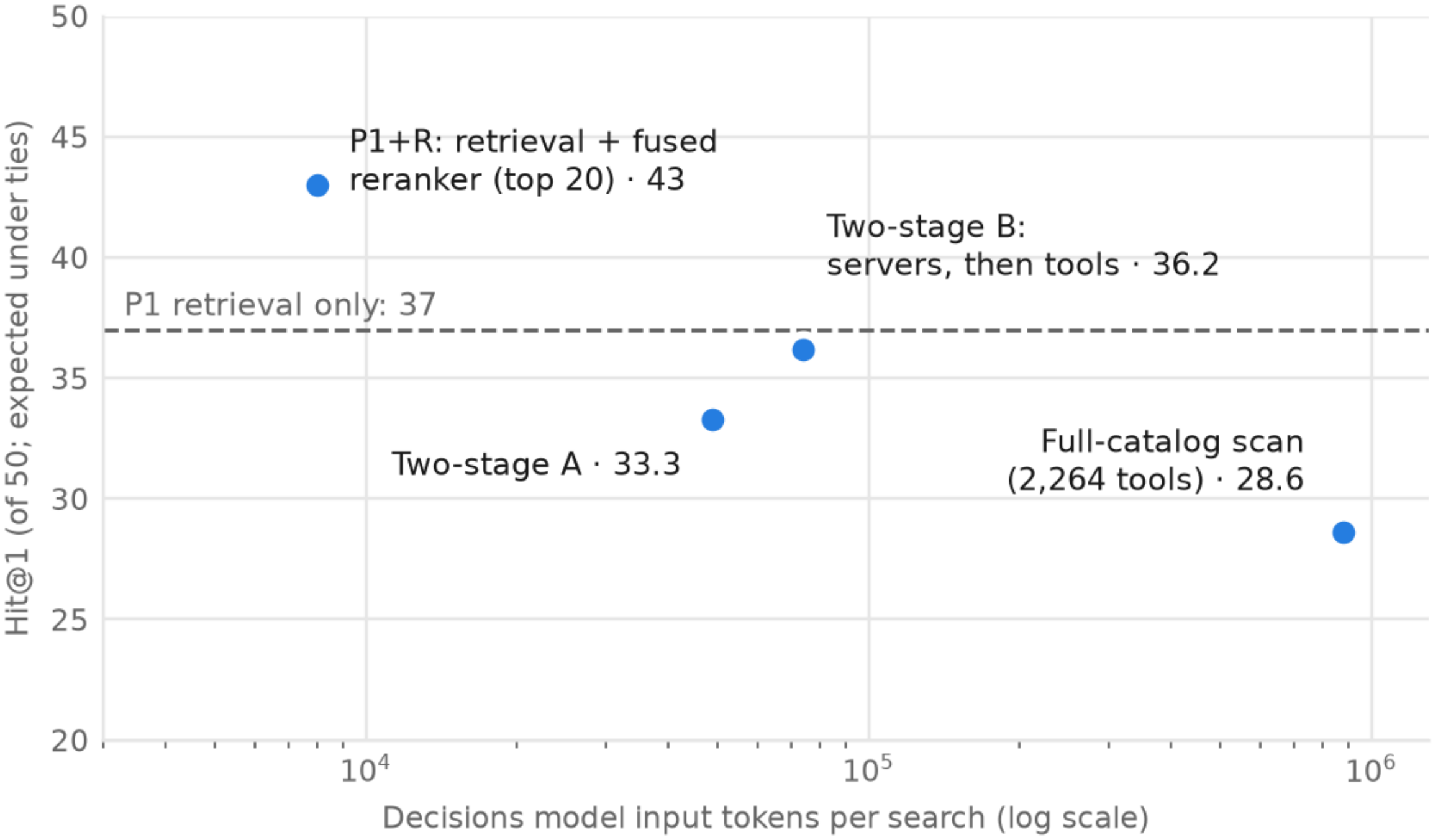

*Figure 3. Hit@1 against the Decisions model's input tokens per search (log scale). Ordering retrieval's top 20 is both the most accurate and about 100 times cheaper than scanning the whole catalog. The reranker's token count is approximate.*

**Scanning the whole catalog.** One yes/no question per tool, 2,264 per query in 12 requests of up to 200 questions. The model is sharp enough to put the expected tool in the top 10 for about 49 queries and in the top 20 for all 50, better recall than retrieval. But its probabilities saturate: for 21 of 50 queries two or more tools tie at the top probability (up to 21 tools), so Hit@1 depends on tie-breaking and ranges from 22 (worst) through 28.6 (expected) to 42 (best). It is also expensive: about 882,000 input tokens and 12.8 s per search in sequence, or about 2 s with the 12 requests sent at once. Across the run, 7,019 of 113,200 questions (6.2%) were refused, concentrated in security and telecom queries (up to 1,857 refusals for one query); refusals repeated identically on resubmission.

**Servers first, then tools.** To cut cost, stage 1 scores the 162 servers and stage 2 scores only the tools of the selected servers. With server descriptions alone (variant A), the expected server was the top choice for 32 queries and in the top 3 for 41; adding each server's tool names (variant B) raised that to 35 and 49. The best end-to-end configuration, variant B with the top 3 servers, reached Hit@1 of 36.2 (expected) and Hit@5 of 49 at about 74,000 tokens and 1.7 s. That is about one-twelfth of the flat scan's tokens with similar Hit@5, but no better at Hit@1 than retrieval alone, and stage 1 misses cap recall.

**Laya.** Used in the reranker's place, its own order was clearly worse than retrieval (Hit@1 16 vs 37). The best fusion raised Hit@5 to 47 but lowered Hit@1 to 35, and choosing the setting on half of the queries and testing on the other half showed no reliable gain. Scanning the whole catalog, it ranked the correct tool first for none of the 21 queries it completed, often hundreds of places down, and gave scores above 0.9 to wrong tools; 29 of the 50 full-catalog requests failed with server errors.

**Text versus image.** A small test on 10 queries rendered the top 20 candidates' descriptions as an image instead of text. The model read all 20 tool names from the image correctly and rejected 20 absent names. Ranking was identical (Hit@1 9 of 10 both ways, against 8 for retrieval), with about 11% fewer input tokens for the image but about 2.5 times the latency (median 1.4 s vs 0.55 s). We kept text.

**Takeaway.** The same LLM that reaches Hit@1 of 44 when ordering retrieval's top 20 reaches only 28.6 (expected) when scanning the whole catalog, at roughly 100 times the tokens. Retrieval does more than save cost: it removes the near-duplicate and loosely related tools that produce ties at the top. Retrieval to narrow, and a classification model to order the short list, beat either alone.

## 6.4 Production usage

The benchmark measures whether the right tool is offered. Production logs show what agents actually run. They cover 1,282 people, 147 servers and 763 distinct tools executed after a search, and 538 people, 88 servers and 377 tools executed by exact name.

**Table 4. Position of the executed tool in the search results, for 13,395 executions after semantic search that logged a position.**

| Position | Executions | Share | Cumulative | Call success |
| --- | --- | --- | --- | --- |
| 1 | 7,020 | 52.4% | 52.4% | 96.5% |
| 2 | 2,044 | 15.3% | 67.7% | 95.6% (2–3) |
| 3 | 1,503 | 11.2% | 78.9% | |
| 4–5 | 1,621 | 12.1% | 91.0% | 95.9% |
| 6–10 | 1,122 | 8.4% | 99.4% | 94.7% |
| 11 or lower | 85 | 0.6% | 100% | 95.3% |

MRR of the executed position: 0.678. Counting each (person, query, tool) once: 49.4% first, 76.4% top 3, 88.6% top 5, 98.8% top 10.

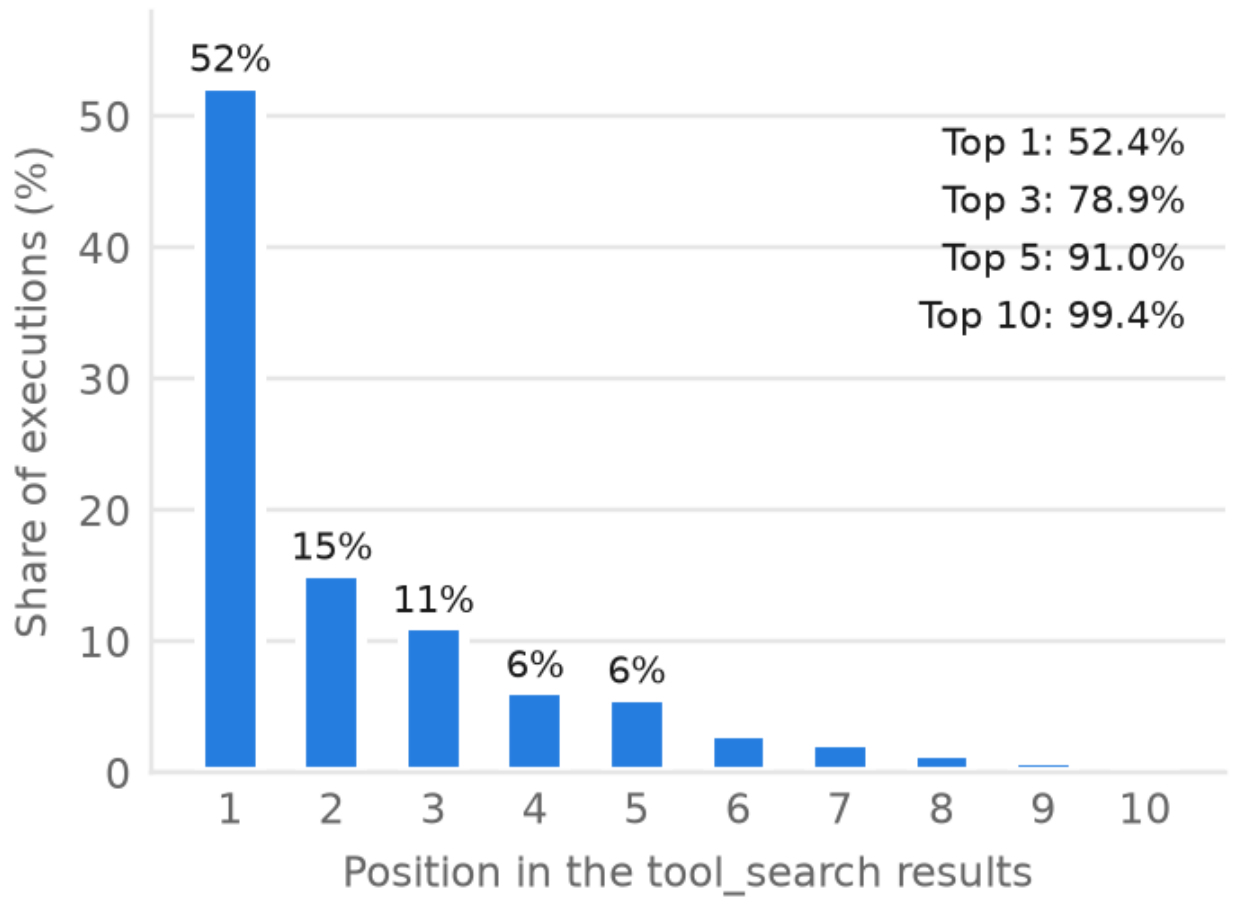

*Figure 4. Position of the executed tool in the search results, production, positions 1–10 (0.6% of executions were below position 10).*

**Agents read past the first result, and order still matters.** Half of the executions used the first result and 91% a top-5 result, so the top of the list is where tools are chosen. Call success barely depends on position (96.5% at position 1, 94.7% at positions 6–10): when an agent runs a lower-ranked tool, it is usually a deliberate choice after reading, not a failure. Better ordering therefore saves the agent reading, and context, more than it prevents errors. Execution position is not correctness: an agent may run a tool that is not the best one, and a query whose results did not help leaves no execution. The weekly share of first-position executions ranged from 46% to 61% over the period; deployments overlapped with changes in users and servers, so we do not attribute changes in it to any one mechanism.

**Table 5. Semantic search versus exact names, October 3–28 (complete days only).**

| Path | Executions | Share | People | Call success | Not found |
| --- | --- | --- | --- | --- | --- |
| Semantic search | 7,874 | 35.6% | 821 | 95.8% | 0.25% |
| Exact name | 14,251 | 64.4% | 524 | 98.0% | 0.16% |

354 people used both paths.

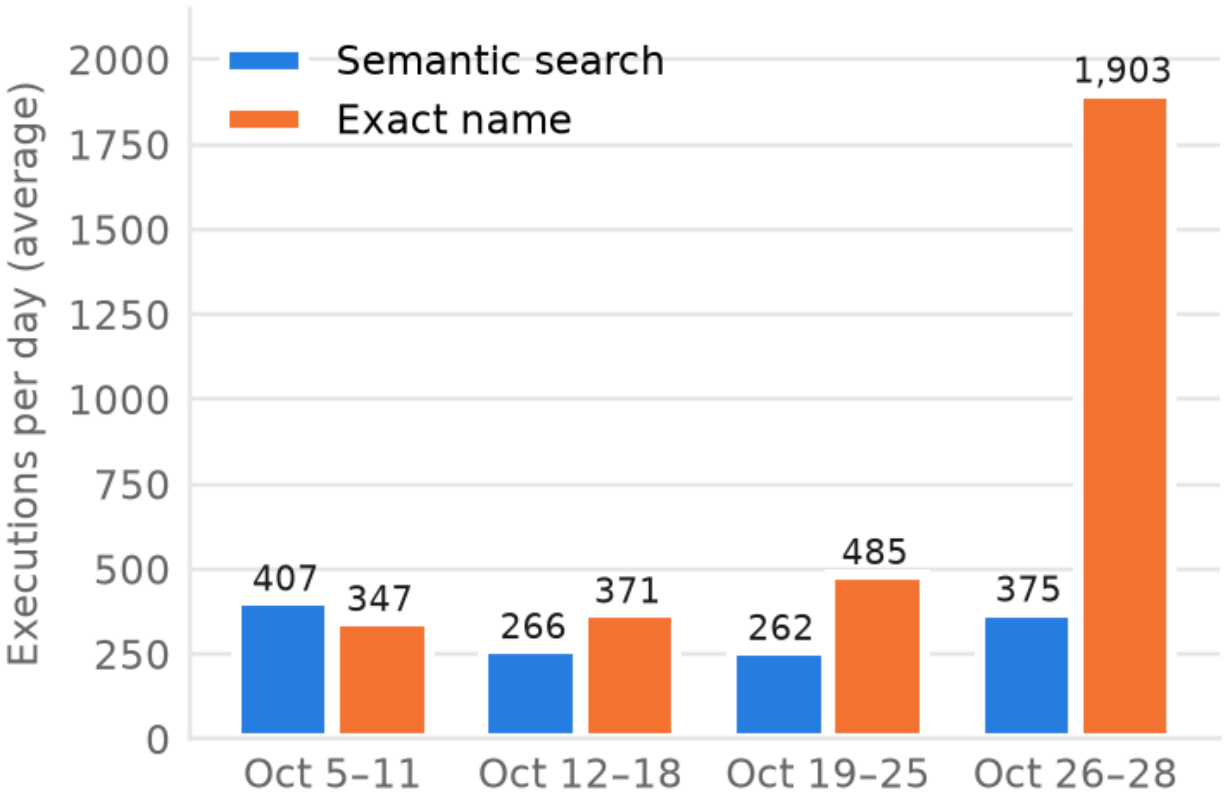

*Figure 5. Average executions per day by discovery path, complete days only (the last period is October 26–28). Exact-name executions rose from about 350 to about 1,900 a day, while semantic executions stayed between about 260 and 410.*

**Exact names are the main path.** Nearly two-thirds of executions in the overlapping period were addressed by exact name, and their daily volume grew more than fivefold in four weeks while search-based executions did not grow (Figure 5). Exact-name executions also failed less often (2.0% vs 4.2%). This is the use Section 4.3 was built for, and it means that for many calls the quality of name resolution matters more than ranking.

**Supplied names are often not the stored names.** In 507 of 15,851 exact-name executions (3.2%), the tool that ran had a different name from the one requested, and 92.7% of those calls succeeded. In 408 the agent passed a tool name without its server prefix (for example queryTable for a ticketing server's <server>_queryTable) and the gateway resolved it to the stored name; in 88 the names differed only by case, separator or a stray leading space. In 11 the tool resolved to a different server, such as a testing instance instead of the internal one; these are the cases the low-confidence rule of Sections 4.3 and 4.6 exists for. Without tolerant resolution, these 496 near-miss calls would have failed or needed another search.

## 6.5 Latency and cost

The reranker added a median of 324 ms (p95 662 ms, maximum 735 ms) per query, under its 800 ms timeout. For comparison, a tool_search call without the reranker took a median of about 1.06 s end to end from the client. Each query sends about 20 questions in one request. Of about 1,000 questions, 18 were refused (1.8%), concentrated in three queries about security analysis and telecom testing; refusals score 0.5.

# 7 Failure Analysis

**Not retrieved.** "Find presentation slides about merchant pricing" never returned the expected tool in the top 20 in any configuration. Its description does not use the words a user would, and no reordering can fix a missing candidate. Description quality is the limit for recall.

**Displaced by history.** "Check the health of my laptop" was first under P0 and fifteenth under P1. The unbounded version had injected the tool from the user's history. Under the bounded rule, a tool that retrieval ranks low cannot be rescued by usage, by design. We accept this: the alternative was the 21 queries where history overrode a better match.

**Near-duplicate tools.** The registry has servers whose tools are identical or nearly so (two pairs in the benchmark corpus, and development and production instances of the same service). Choosing between them is left to the agent, guided by tool descriptions and the skill (Section 4.6).

**Refusals.** The reranker refused questions about malware analysis and telecom testing more than others. The neutral score keeps them from being buried, but a model with fewer refusals on security topics would help in an enterprise catalog with many security tools.

# 8 Discussion and Limitations

**Small, synthetic benchmark.** 50 queries written from the registry, with one expected tool each. Real requests are vaguer and can be satisfied by several tools. The intervals in Table 1 are wide.

**Same queries for design and evaluation.** The instruction wording and the fusion weight were explored on the same 50 queries used to report results. The paired tests show the direction of each change is unlikely to be chance, but the reported levels are optimistic.

**One user.** All runs used one account, so personalization reflects one usage history.

**Ranking is not task success.** Hit@K measures whether the right tool is offered, not whether the agent picks it and completes the task. The production logs (Section 6.4) record what agents ran and whether the call succeeded, not whether it was the best tool for the request. Sign-in at execution and the agent-side skill are described but not evaluated here.

**Logs.** Discovery method, query and position are reported by the agent, not observed by the gateway, and only for calls where the agent filled the optional field, so the logs are a self-reported subset of all executions. The executed names, mismatch flag and outcome are recorded by the gateway. The exact-name export was truncated, so its counts cover October 3–29 only, and the period mixes deployments, users and servers, so trends over time are not attributed to any one change.

**Generality.** The reranker uses OpenAI's Decisions model. The method (pointwise yes/no questions, RRF fusion, timeout fallback) only needs a model that returns calibrated probabilities.

**Future work.** Beyond a larger log-derived benchmark with held-out queries, end-to-end task measurements, and evaluations of sign-in at execution and the agent-side skill, we plan to show each person which returned tools they have run successfully before, as a tie-breaker between near-identical tools, and to extend discovery from tools to other kinds of context and to multi-step execution, which we will report separately.

## 9 Conclusion

Once retrieval puts the right tool in the candidate list, order is what matters, and every signal added to a flat RRF score has to be sized against the gap between adjacent ranks. An unbounded usage boost halved Hit@1 relative to the bounded one. An LLM reranker fused with retrieval raised Hit@1 from 74% to 86% with no regressions, and fusion kept it from depending on one prompt. Exact-name resolution lets agents skip search when they already know the tool, and stable descriptions keep permission grants and caches valid. Tools stay discoverable before sign-in, and the sign-in link arrives at the moment the user needs it. In production, agents chose from the top five results 91% of the time, and addressed tools by exact name more often than by search.

## Appendix A. Reproducibility

Configuration values: $k = 60$, $N = 20$, $f = 0.06$, $H = 30$ days, $C = 5$, $\lambda = 0.2$, minimum uses 2, reranker timeout 800 ms, $w = 1$, choice threshold 0.10, at most 200 questions per request. Decisions model: gpt-6-luna. The gateway code, server registry and evaluation queries are internal to PayPal and are not released.